\documentclass[10pt,conference]{IEEEtran}

\AtBeginDocument{%
  \providecommand\BibTeX{{%
    \normalfont B\kern-0.5em{\scshape i\kern-0.25em b}\kern-0.8em\TeX}}}

\usepackage{
  latexsym,        
  color,           
  xcolor,          
  multirow,        
  array,           
  listings,        
  enumitem,        
  multicol,        
  balance,         
  graphicx,        
  hyperref,        
  url,             
  algorithmic,     
  textcomp         
}
\usepackage[normalem]{ulem}
\usepackage{subcaption}
\usepackage[linesnumbered,ruled,vlined]{algorithm2e}
\SetKw{Continue}{continue}  
\usepackage{tikz}
\usepackage{amsmath}
\usetikzlibrary{positioning}
\usepackage{booktabs}
\usepackage{tabularx}
\usepackage{array}

\newcolumntype{P}[1]{>{\centering\arraybackslash}p{#1}}

\newtheorem{auxdefn}{Definition}[section]

\newtheorem{auxexample}{Example}[section]

\begin{document}

\title{An Empirical Study of Optimization-Type-Aware Test Generation for Compiler Fault Localization}




\author{
    \IEEEauthorblockN{Han Le Bao Do}
    \IEEEauthorblockA{
        \textit{Department of Mathematics and Computer Science}\\
        \textit{Davidson College}\\
        Davidson, NC, USA\\
        hado@davidson.edu
    }
    \and
    \IEEEauthorblockN{HeuiChan Lim}
    \IEEEauthorblockA{
        \textit{Department of Mathematics and Computer Science}\\
        \textit{Davidson College}\\
        Davidson, NC, USA\\
        telim@davidson.edu
    }
}


\maketitle

\begin{abstract}
Compiler fault localization often relies on passing and failing test programs. However, generating these programs can require expensive mutation search and/or program analysis, including control-flow and data-flow graphs. With the advancement of modern large language models (LLMs), there is ongoing research into the effectiveness of LLMs in generating test programs to localize faults in compiler source code. In this work, we investigate whether LLMs can generate effective test programs using limited bug information, particularly the optimization pass suspected of containing the fault. To investigate this question, we developed OptWit, an LLM-based prototype that uses optimization-specific guidance to generate and validate test programs for compiler fault localization. We evaluated OptWit using OpenAI's GPT-5.2 on 59 real LLVM bugs that span 14 optimization types. We compared its fault-localization and runtime performance against a baseline approach, RecBi. OptWit localized 31 of the 59 bugs within Top-10, compared with 29 for RecBi, while achieving approximately 4.5$\times$ lower median runtime on the 54 bugs where both approaches successfully generated passing witnesses. These results suggest that LLM-based witness generation with limited optimization-specific information can achieve competitive fault localization at significantly lower runtime.
\end{abstract}


\section{Introduction}\label{sec:introduction}

Compilers play a fundamental role in modern software by translating source code into executable machine instructions. Optimizing compilers, such as LLVM Clang~\cite{llvm_clang}, transform the source code into an intermediate representation (IR) and apply optimizations before generating machine code. However, bugs in these transformations can produce incorrect machine code, leading to program failures or unexpected behavior. Although some failures are immediately apparent, such as crashes with error messages, others silently produce incorrect results, making them difficult to detect and diagnose.

To localize faults in compiler source code, existing approaches often generate additional test programs, called witnesses or witness programs, by mutating a failing seed program, typically a proof-of-concept program provided in a bug report.
For example, DiWi~\cite{chen2019compiler} generates passing witness programs through local mutations of a failing seed program and uses compiler execution coverage to rank suspicious source files. In a later work, Chen \textit{et al.} proposed RecBi~\cite{chen2020enhanced}, which extends DiWi with structural mutations and memoized search to guide witness generation.
More recently, LLM4CBI~\cite{tu2024isolating} has explored LLM-based witness generation guided by control- and data-flow analysis and validation feedback. 

This motivates an alternative question:
\textit{Can effective witness programs be generated efficiently without expensive program analysis?}
Rather than developing increasingly sophisticated mutation-search or program-analysis techniques, we investigate whether LLMs can generate useful witnesses with limited optimization-specific information. In particular, we consider the suspected optimization type involved in a compiler failure, such as induction-variable optimization, control-flow simplification, or memory optimization.
This information does not identify the faulty source file or function, but may help guide witness generation toward relevant program constructs.

To investigate this question, we developed \emph{OptWit}, an LLM-based prototype that uses optimization-specific mutation policies to generate and validate witness programs. Given a failing seed program and a suspected optimization type, OptWit guides the LLM using a manually constructed policy that specifies which program properties to preserve, modify, or avoid. The generated programs are validated under bug-triggering and bug-avoiding compiler configurations. OptWit then selects witnesses using compiler coverage similarity and mutation-category diversity before applying spectrum-based fault localization to rank suspicious compiler source files. Unlike approaches that use explicit program analysis to identify mutation targets, OptWit relies on the LLM to determine where and how to modify the program.

We evaluate OptWit on 59 real LLVM bugs spanning 14 suspected optimization types and compare its fault-localization effectiveness and witness-generation runtime against RecBi. OptWit localizes 31 bugs within Top-10, compared with 29 for RecBi, although RecBi achieves better Top-5 results (23 versus 18). On the 54 bugs for which both approaches successfully generate passing witnesses, OptWit achieves a median witness-generation runtime of 13.35 minutes, compared with 60.10 minutes for RecBi, approximately 4.5$\times$ lower. These findings provide preliminary evidence that LLM-based witness generation with limited optimization-specific guidance can achieve competitive fault localization with substantially shorter runtime under the evaluated procedures.

This paper makes the following contributions:
\begin{itemize}
    \item We investigate the feasibility of LLM-based witness
    generation using limited information about the suspected
    optimization type, without requiring expensive program
    analysis for mutation targeting.

    \item We develop OptWit, a prototype that generates and
    validates witness programs using optimization-specific
    mutation policies and selects witnesses based on compiler
    coverage similarity and mutation-category diversity.

    \item We empirically evaluate OptWit's fault-localization
    effectiveness and witness-generation runtime against RecBi
    using 59 real LLVM bugs, and examine performance differences
    across optimization types.
\end{itemize}
\section{Background}\label{sec:background}
This section introduces the basic concepts of compiler fault localization and witness test programs needed to understand our approach. Readers familiar with witness-based compiler fault localization can skip this section.

\subsection{Compiler Fault Localization}
Compilers are large and complex software systems. A modern optimizing compiler may contain many front-end analyses, middle-end optimization passes, target-independent transformations, target-specific lowering steps, and backend code-generation components. When a new bug is identified through either daily use or fuzz testing, the observed failure behavior is rarely sufficient to directly identify the culprit component in the compiler. This is because even a small program can exercise many files and functions during the compilation. Thus, compiler developers often need additional evidence to accurately pinpoint the compiler component that is responsible for the failure.

Existing approaches rank compiler code elements, such as files, classes, functions, and statements, according to their suspiciousness. Given a failing seed program, a compiler configuration that triggers the failure, and a reference behavior, the goal is to produce a ranked list of suspicious elements. Many compiler bug isolation techniques use information collected from compiler executions, such as code coverage, to compare executions that trigger the bug with executions that do not. 

\subsection{Witness Test Programs}
A witness test program is a program derived from the original failing seed that can provide additional evidence for fault localization. A generated witness is useful for localizing a fault in the compiler source code when it helps distinguish compiler behavior related to the bug from behavior common to many compilations, i.e., behavior not necessarily related to the bug. Witness programs are often produced by mutating the failing seed program and then checking whether the generated program still exposes the compiler failure.

There are two types of witness programs. A failing witness that still triggers the compiler bug and a passing witness that no longer triggers the bug but remains similar to the original seed. Passing witnesses are especially useful because they can help to eliminate innocent compiler code. For example, if a specific statement is executed during the optimization of both the failing and passing programs, it may be common to optimize such programs. On the other hand, if a statement is executed during buggy optimization but not during passing optimization, it is considered more suspicious than the others. This idea is central to many witness-based compiler fault isolation techniques, where generated passing tests are used to contrast against the original failing test.
\section{Approach}\label{sec:approach}
\begin{figure*}[h!]
    \centering
    \includegraphics[width=\textwidth]{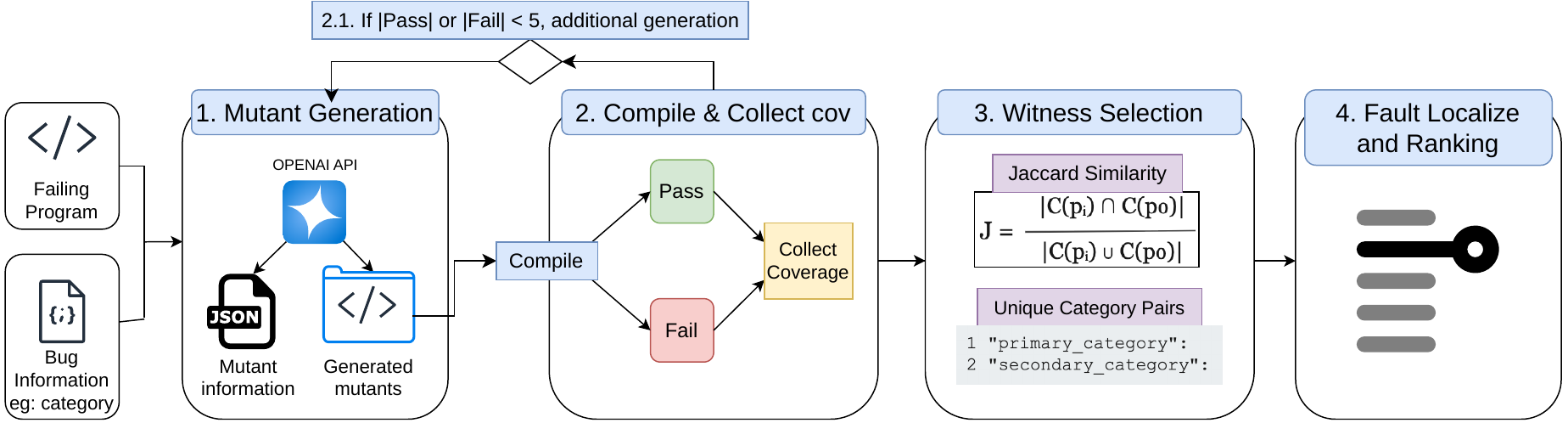}
    \caption{Overview of our optimization-aware witness-generation pipeline.}
    \label{fig:pipeline}
\end{figure*}

Figure~\ref{fig:pipeline} illustrates our optimization-aware
witness-generation pipeline. Given a failing seed program
$p_0$ and a suspected culprit optimization $O_0$ the pipeline 
proceeds as follows:

\begin{enumerate}
    \item Prepare an optimization-specific mutation policy
    for $O_0$. The policy specifies optimization-relevant
    properties to preserve, permitted mutation categories,
    prohibited transformations, and validity constraints.

    \item Provide $p_0$, $O_0$, and the mutation policy to
    the LLM to generate an initial set of candidate programs.
    Each candidate is accompanied by a primary mutation
    category and an optional secondary category.

    \item Compile and execute each candidate under
    passing and failing compiler options.
    Invalid programs, such as those that fail compilation or execution 
    due to the incorrect mutation not necessarily related to the target 
    bug, are discarded. The remaining programs are classified as
    passing or failing based on the execution behavior. If either
    class contains fewer than a predefined threshold,
    additional programs are generated using previously
    validated examples from that class. The new candidates
    undergo the same validation process.

    \item Collect compiler source-code coverage for the
    valid passing and failing programs under the
    bug-triggering configuration. Compute each candidate's
    Jaccard similarity to the coverage of $p_0$ using
    covered compiler statements.

    \item Select passing and failing witnesses separately.
    Within each class, candidates are ordered by descending
    coverage similarity to $p_0$. Candidates with identical
    coverage to the seed are excluded. We then traverse
    each ordered list and retain the first candidate for
    each unique \textit{primary category} and
    \textit{secondary category} pair. This prioritizes
    coverage similarity while maintaining diversity across
    mutation categories.
\end{enumerate}

Finally, we apply spectrum-based fault localization (SBFL) using the selected failing witnesses, including the original seed program, and the passing witnesses. We compute statement suspiciousness using the Ochiai~\cite{abreu2007testing} metric and aggregate the scores to rank suspicious compiler source files.

\subsection{Optimization-Specific Mutation Policies}
\label{sec:mutation-policies}

Different optimizations depend on different program properties. For example, loop vectorization~\cite{llvm_vectorizers} depends on loop bounds, induction variables, and memory dependencies, whereas early common subexpression elimination (EarlyCSE)~\cite{llvm_earlycse} depends on repeated expressions and relationships between loads and stores. We therefore define a separate mutation policy for each suspected optimization type rather than applying the same rules to every bug.

We determine the suspected optimization by examining each bug report. When the reporter suggests a potentially responsible optimization, we use that information. If such information is not available from the report, we inspect the proof-of-concept program and reported failure to make an informed guess. We do not use the confirmed culprit to make this determination. Thus, the optimization provided to OptWit is a hypothesis rather than ground truth. Our experiment therefore examines the effectiveness of witness generation using an informed but potentially incorrect optimization hypothesis, rather than assuming perfect knowledge of the faulty pass. This approximates the intended use of OptWit with a future automated optimization identifier.

We manually develop the mutation policies by examining the corresponding LLVM optimizations~\cite{llvm_passes} and identifying program properties that may affect their behavior. For an optimization $o$, we define its policy as
$M_o = \langle F_o, C_o, A_o, R_o \rangle$.
Table~\ref{tab:mutation-policy} summarizes the four components. The policy specifies what should be preserved, what can be changed, what should be avoided, and the constraints on program validity. It guides the types of mutations the LLM can make, while leaving the LLM to decide where and how to modify the program.

\begin{table}[t]
\centering
\caption{Components of an optimization-specific mutation policy.}
\label{tab:mutation-policy}
\small
\begin{tabular}{@{}clp{0.62\columnwidth}@{}}
\toprule
Symbol & Component & Description \\
\midrule
$F_o$ & Preserve & Program properties that should remain unchanged. \\
$C_o$ & Modify & Program changes allowed by the policy. \\
$A_o$ & Avoid & Changes that could prevent the target optimization and make the mutant irrelevant. \\
$R_o$ & Validate & Constraints on program validity, termination, and the output oracle. \\
\bottomrule
\end{tabular}
\end{table}



In addition to the four components, each policy defines a list of mutation categories. 
Table~\ref{tab:mutation-categories} lists the mutation categories for loop vectorization. Each category identifies a type of program modification that the LLM can apply. For example, \texttt{loop-bound-trip-count} targets changes to loop bounds or iteration counts, while \texttt{reduction} targets loop-carried reduction operations. For each generated program, the LLM selects a primary category for the main modification and an optional secondary category for an additional change. The value \texttt{none} indicates that no secondary modification applies. These categories are also used to diversify witness selection (Section~\ref{sec:witness-selection}).

\begin{table}[t]
\centering
\caption{Mutation categories for loop vectorization.}
\label{tab:mutation-categories}
\footnotesize
\setlength{\tabcolsep}{5pt}
\begin{tabular}{@{}ll@{}}
\toprule
\texttt{loop-bound-trip-count} &
\texttt{induction-variable} \\
\texttt{loop-structural-rewrite} &
\texttt{loop-body-representation} \\
\texttt{reduction} &
\texttt{memory-access} \\
\texttt{conditional-control} &
\texttt{nested-loop} \\
\texttt{loop-exit-condition} &
\texttt{additional-dependence} \\
\texttt{none} & \\
\bottomrule
\end{tabular}
\end{table}

\subsection{LLM-Based Candidate Generation}
\label{sec:candidate-generation}

As discussed earlier, OptWit provides the LLM with a failing seed program $p_0$, the bug description, compiler (both the failing and passing) options, suspected optimization $O_0$, and its policy $M_{O_0}$. The LLM is asked to identify code likely to exercise that optimization and generate small, preferably single-property mutations. It can vary expressions, control flow, or memory operations within the policy's boundaries, while preserving the original output oracle and intended behavior. This gives the LLM room to explore different optimization decisions without requiring OptWit to specify mutation locations through program analysis.

The LLM returns a structured JSON response containing the generated candidates. Each candidate includes a unique identifier, the complete C source code, the original and modified code snippets, and the primary and secondary mutation categories defined in Section~\ref{sec:mutation-policies}. It also provides a brief explanation of the intended modification. OptWit parses the JSON response and extracts each candidate's source code into a separate \texttt{.c} file for validation. The mutation categories are retained for witness selection.

\subsection{Program Validation and Additional Generation}
\label{sec:filtering-metadata}

Generating a syntactically plausible program does not guarantee a useful witness. OptWit therefore compiles and runs each candidate under two compiler options: one known to trigger the reported bug on $p_0$, and one under which the compiled seed program behaves correctly. For example, bug 15920~\cite{llvm_bug_15920} reports that the optimization option \texttt{-O3} triggers a bug in LLVM's Clang, causing a random number to be output when running the compiled seed program, while the option \texttt{-O2} or below does not. 

OptWit compiles each generated C program twice, once with the bug-triggering optimization options and once with the bug-avoiding options, and executes both compiled programs. If their outputs are identical, the candidate is classified as \emph{passing}; otherwise, as \emph{failing}.

\subsection{Compiler Coverage and Witness Selection}
\label{sec:witness-selection}

Not all programs are equally useful for investigating a compiler bug. Consider a seed program \(p_0\) that triggers the bug during compilation and a modified program that does not. If both programs execute nearly the same compiler code, comparing their executions may help identify what causes the bug. On the other hand, a passing program that executes substantially different compiler code provides a less informative comparison because the generated program may be simply a different program that is not necessarily related to the bug in the compiler. To identify useful passing candidates, OptWit collects compiler source-code coverage for each valid candidate and the bug-triggering program \(p_0\). 

All passing and failing witness programs are compiled using the same bug-triggering optimization configuration when collecting compiler coverage. For example, all candidate programs for bug 15920 are compiled with \texttt{-O3}. This allows us to compare their compiler coverage without introducing differences caused by different optimization flags.

Let $C(p)$ be the set of compiler statements covered while compiling program $p$. We measure the similarity of candidate $p_i$ to the failing seed \(p_0\) using the Jaccard similarity:

\begin{equation}
J(p_i,p_0)=
\frac{|C(p_i)\cap C(p_0)|}{|C(p_i)\cup C(p_0)|}.
\end{equation}

A larger value indicates greater overlap in the compiler statements covered by $p_i$ and $P_0$. However, similarity alone could lead to selecting several nearly identical mutations. To further diversify the selected witness programs that will be used in the fault localization, OptWit combines this score with the mutation categories assigned by the LLM.

Passing and failing programs are considered separately. Within each class, OptWit ranks programs by the Jaccard similarity of their compiler coverage to that of $p_0$, excluding programs with identical coverage, i.e., $J(p_i,p_0) = 1.0$. It then keeps the highest-similarity candidate for each distinct pair of primary and secondary mutation categories. The selected sets, $P_w^p$ and $P_w^f$, therefore favor similar compiler executions while retaining variety in the mutations that produced them. Category diversity is a selection criterion, not a claim that the selected programs necessarily have distinct coverage.

\subsection{Fault-Localization Ranking}
\label{sec:ranking}

Finally, OptWit applies spectrum-based fault localization (SBFL) to the original failing seed, the selected failing witnesses $P_w^f$, and the selected passing witnesses $P_w^p$. The underlying idea is to assign higher suspicion to compiler statements covered more often by failing programs than by passing ones. We use the Ochiai~\cite{abreu2007testing} score:

\begin{equation}
\operatorname{Ochiai}(s)=
\frac{e_f(s)}
{\sqrt{\left(e_f(s)+n_f(s)\right)
\left(e_f(s)+e_p(s)\right)}},
\end{equation}

where $e_f(s)$ and $n_f(s)$ denote the numbers of failing programs that execute and do not execute statement $s$, respectively, and $e_p(s)$ denotes the number of passing programs that execute statement $s$. We average the suspiciousness scores of statements covered by at least one failing program within each compiler source file, then rank files in descending order. The result is a list of files for developers to inspect, rather than a claim that OptWit has identified the fault's exact location.
\section{Experimental Evaluation}
\label{sec:evaluation}

We developed an LLM-based prototype, OptWit, to investigate our core research question: \textit{Can effective witness programs be generated efficiently without expensive program analysis?} Our evaluation addresses the following research questions:

\begin{itemize}
    \item \textbf{RQ1: Overall effectiveness.}

    How effective is LLM-based witness generation using limited optimization-specific information for file-level compiler fault localization?

    \item \textbf{RQ2: Optimization types.}

    How does the effectiveness of LLM-based witness generation for compiler fault localization vary across LLVM optimization types?

    \item \textbf{RQ3: Runtime.}

    How does OptWit's witness-generation runtime compare with that of RecBi?


\end{itemize}

\subsection{Experimental Setup}

\textbf{Environment.} The experiments were conducted on a virtual machine equipped with 16 vCPUs (AMD EPYC Milan) and 62 GB of RAM, running Ubuntu 24.04.4 LTS.

\textbf{Implementation.} We implemented OptWit in Python, using the OpenAI Python SDK~\cite{openai_python} to communicate with the LLM and Python's built-in JSON library to process its responses. All generated test programs are written in C and compiled using the corresponding buggy LLVM/Clang~\cite{llvm_clang} revision for each bug. We use GNU \texttt{gcov}~\cite{gcc_gcov} to collect compiler source-code coverage. Jaccard similarity and Ochiai suspiciousness scores are computed using Python scripts.

\textbf{Selected LLM.} We used OpenAI's GPT-5.2~\cite{openai2025gpt52} with a temperature of 1.0 and the default settings for other generation parameters, including reasoning effort and top-$p$.

\textbf{Benchmark.} We initially targeted 60 real LLVM compiler bugs that RecBi used as its benchmark. Of these, 59 were successfully reproduced in our experimental environment. 
For each bug, we provide the bug-triggering C program, the corresponding buggy LLVM version, and the suspected optimization type as input to the LLM. We use the ground-truth faulty source file to determine their positions in the ranking produced by OptWit. Each bug is evaluated over five independent runs.


\subsection{Baseline}

We use RecBi~\cite{chen2020enhanced}, an established mutation-based compiler fault localization approach that extends DiWi~\cite{chen2019compiler}, as our baseline. RecBi was selected because it is a later approach by the same research group that reported improved localization effectiveness over DiWi. We use RecBi to assess the localization effectiveness and runtime of OptWit's witness generation.

\subsection{Evaluation Metrics}

We use the Top-$k$ metric, where {\em k = \{1, 3, 5, 10\}}, for measuring the fault localization effectiveness, using the median fault localization rank across five runs for each bug. Top-$k$ measures the number of bugs for which a faulty compiler source file is ranked within the first $k$ positions.

Prior studies~\cite{chen2020enhanced,chen2019compiler,yang2022isolating,tu2024isolating,zhou2022locseq,yang2025isolating} also report Top-20 results. However, Kochhar \emph{et al.}~\cite{kochhar2016practitioners} found that developers consider rankings within the Top-10 ``acceptable.'' We therefore focus on Top-1 through Top-10, including Top-3 for a finer-grained comparison.

\subsection{RQ1: Overall Fault-Localization Effectiveness}

\begin{figure}[t]
    \centering
    \includegraphics[width=\columnwidth]{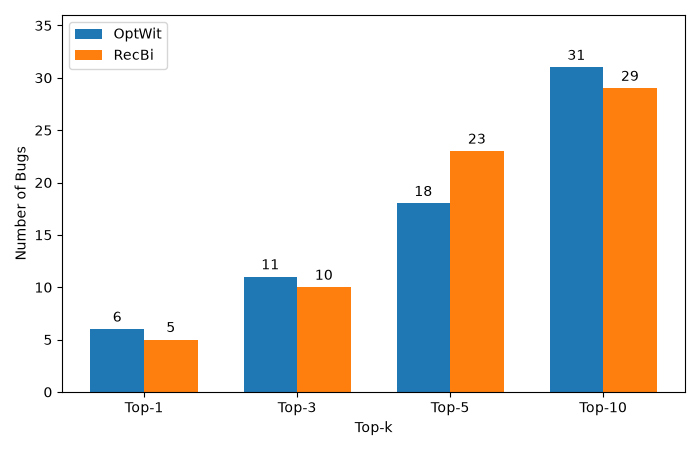}
    \caption{Fault localization results on 59 LLVM bugs.}
    \label{fig:fault-localization-results}
\end{figure}

Figure~\ref{fig:fault-localization-results} compares the file-level fault-localization effectiveness of OptWit and RecBi on 59 LLVM bugs. OptWit successfully generated passing witness programs for 58 bugs, while RecBi succeeded for 55. The remaining cases, where the approaches failed to generate passing witnesses, are counted as unsuccessful localizations in the top results $k$.


OptWit achieves fault-localization effectiveness comparable to RecBi. It localizes 6 bugs within Top-1, compared with 5 for RecBi, and slightly outperforms RecBi at Top-3 (11 versus 10). At Top-10, OptWit localizes 31 bugs, two more than RecBi. However, RecBi performs better at Top-5, localizing 23 bugs compared with 18 for OptWit.

These results indicate that LLM-based witness generation with limited optimization-specific information can achieve competitive fault localization comparable to that of an established mutation-based approach. Although OptWit does not consistently outperform RecBi, its results demonstrate the feasibility of generating useful witnesses without expensive and time-consuming program analysis.

\subsection{RQ2: Effectiveness Across Optimization Types}

To examine how localization effectiveness varies across optimization types, we group the 59 LLVM bugs by their suspected optimization. Table~\ref{tab:type-results} reports the number of bugs in each group and the number successfully localized within Top-10 by each approach.

\begin{table}[h!]
\centering
\caption{Top-10 localization by optimization type.}
\label{tab:type-results}
\small
\setlength{\tabcolsep}{5pt}
\begin{tabular}{lrrr}
\toprule
Optimization type & Bugs & RecBi & OptWit \\
\midrule
Loop Vectorization       & 9  & 7 & 7 \\
Induction Variables      & 7  & 4 & \textbf{5} \\
SimplifyCFG              & 2  & 1 & 1 \\
InstSimplify             & 1  & 0 & 0 \\
InstCombine              & 14 & 7 & 7 \\
CodeGenPrepare           & 10 & 3 & \textbf{5} \\
Merged Load/Store Motion & 2  & 2 & 2 \\
Dead Store Elimination   & 1  & 1 & 1 \\
Function Attributes      & 4  & 1 & 1 \\
Block Placement          & 1  & 0 & 0 \\
EarlyCSE                 & 1  & \textbf{1} & 0 \\
GVN                      & 5  & 1 & 1 \\
Jump Threading           & 1  & \textbf{1} & 0 \\
LICM                     & 1  & 0 & \textbf{1} \\
\midrule
\textbf{Total} & \textbf{59} & \textbf{29} & \textbf{31} \\
\bottomrule
\end{tabular}
\end{table}

OptWit achieves higher Top-10 results in three of the 14 optimization types, while RecBi performs better in two. Both approaches obtain identical results in the remaining nine categories, including Loop Vectorization (7/9) and InstCombine (7/14). OptWit performs better on CodeGenPrepare (5 versus 3), Induction Variables (5 versus 4), and LICM (1 versus 0). In contrast, RecBi performs better on EarlyCSE and Jump Threading, each of which is represented by a single bug.

However, we acknowledge that the uneven distribution of bugs and small sample sizes in several categories limit broader conclusions about individual optimization types. It is our future task to collect more extensive set of bugs to perform more thorough evaluations for each optimization types.

\subsection{RQ3: Runtime}

\begin{figure*}[t]
\centering
\begin{minipage}{0.48\textwidth}
    \centering
    \includegraphics[width=\linewidth]{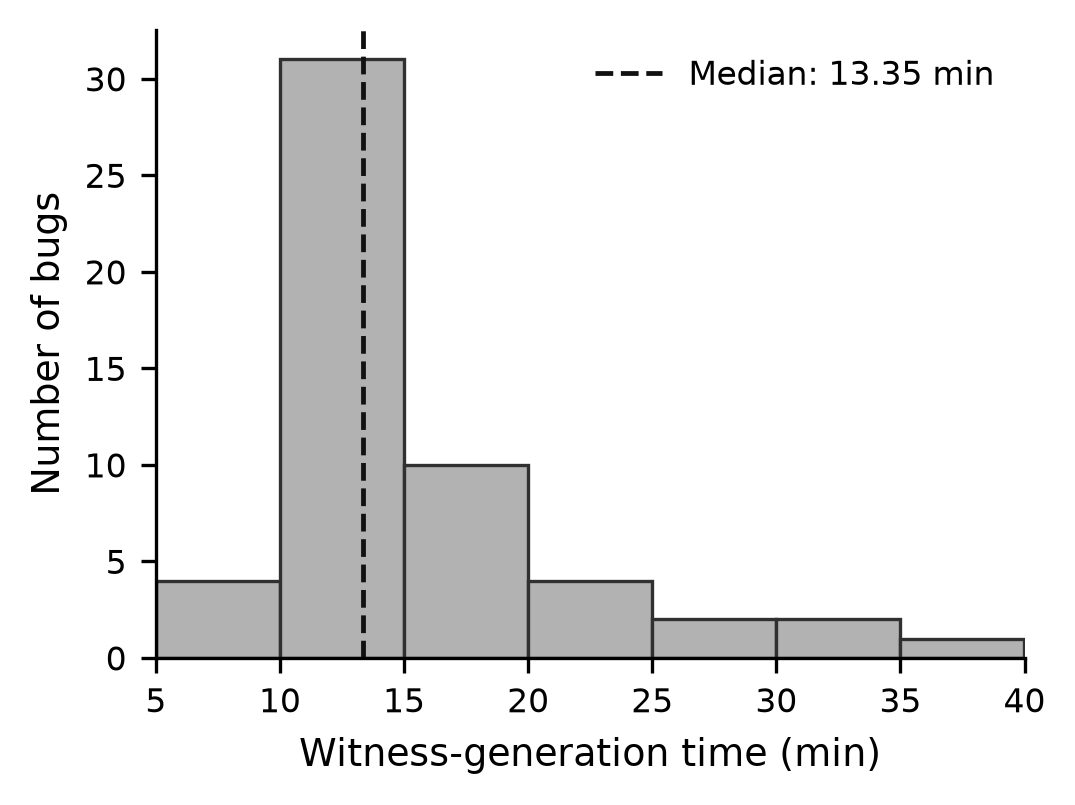}
\end{minipage}
\hfill
\begin{minipage}{0.48\textwidth}
    \centering
    \includegraphics[width=\linewidth]{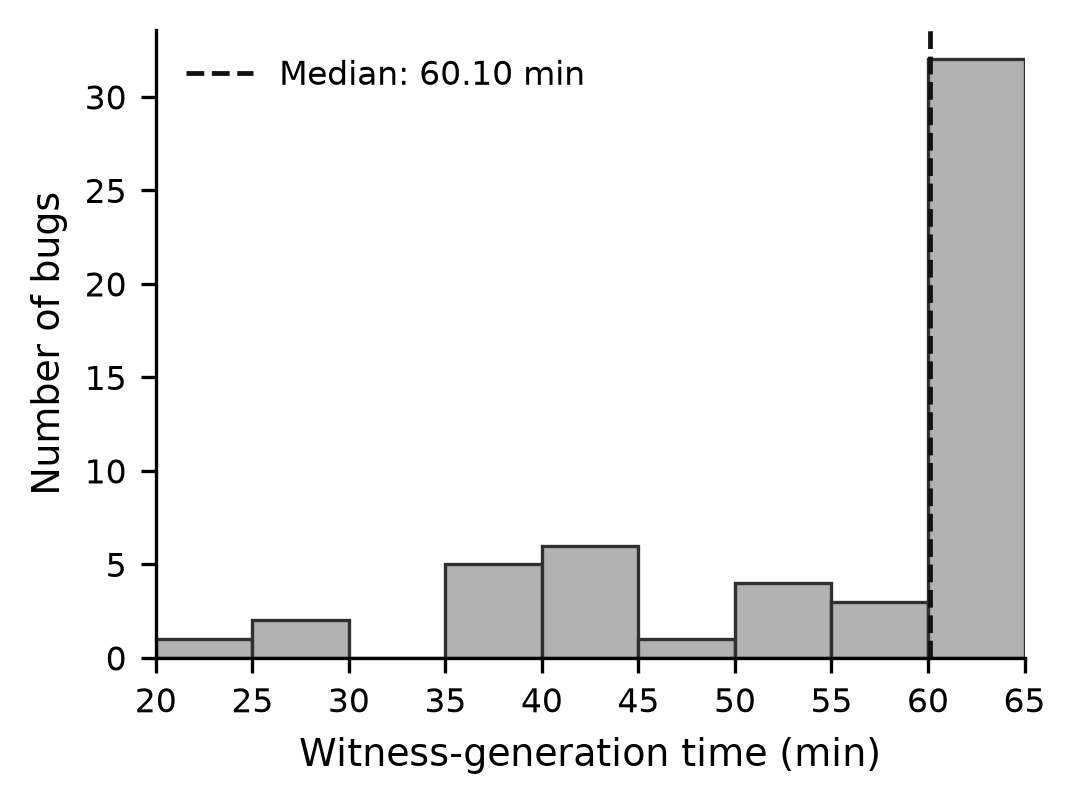}
\end{minipage}
\caption{Distributions of per-bug median witness-generation runtimes for OptWit and RecBi on 54 bugs. The x-axis shows runtime in minutes, and the y-axis shows the number of bugs. Dashed lines indicate the median runtime for each approach.}
\label{fig:runtime-distribution}
\end{figure*}

We compare the witness-generation runtime of OptWit and RecBi. For OptWit, we measure wall-clock time from the start of program generation until the passing and failing witnesses are selected. This includes LLM-based generation, program validation, compiler coverage collection, Jaccard similarity computation, and witness selection. For RecBi, we measure wall-clock time from the start of its witness-generation process until it terminates. For each bug, we report the median runtime across five runs. We then use these per-bug medians to calculate the overall runtime statistics. Table~\ref{tab:efficiency-results} summarizes the runtime statistics, while Figure~\ref{fig:runtime-distribution} presents the distributions of per-bug median runtimes.

Both approaches successfully generated passing witnesses on 54 bugs, which we used for a direct runtime comparison. Among these 54 bugs, OptWit achieves a median runtime of 13.35 minutes, compared to 60.10 minutes for RecBi, which is an approximately 4.5$\times$ difference. 

\begin{table}[h!]
\centering
\caption{Per-bug median runtime statistics in minutes across 54 bugs.}
\label{tab:efficiency-results}
\small
\setlength{\tabcolsep}{5pt}
\begin{tabular}{lrrrr}
\toprule
Method & Min & Median & Mean & Max \\
\midrule
OptWit & 9.19 & 13.35 & 15.57 & 35.17 \\
RecBi  & 23.96 & 60.10 & 53.15 & 60.47 \\
\bottomrule
\end{tabular}
\end{table}

The results show that OptWit is faster on all 54 bugs, indicating that the improvement is consistent rather than driven by a few cases. Figure~\ref{fig:runtime-distribution} supports this finding. OptWit's runtimes are concentrated between 10 and 20 minutes, whereas RecBi's runtimes are heavily concentrated around 60 minutes. This concentration is consistent with RecBi's implementation, which includes a one-hour search limit when passing witnesses have been generated. The search may continue beyond this limit if no passing witnesses are available.

Overall, these results indicate that OptWit achieves
substantially shorter witness-generation runtimes than RecBi
under the evaluated configurations.


\section{Discussion}\label{sec:discussion}

\subsection{Interpretation of the Results}
OptWit achieves competitive, but not consistently better, fault localization than RecBi. It localizes 31 versus 29 bugs within Top-10, but fewer within Top-5 (18 versus 23). Its small gains at Top-1 and Top-3 (6 versus 5 and 11 versus 10, respectively) also suggest that the two approaches produce broadly comparable rankings. At Top-10, Table~\ref{tab:type-results} shows that OptWit leads in three optimization types, RecBi in two, and they tie in nine. Because several types contain only one or two bugs, these differences should not be treated as evidence that either approach is generally more effective for a particular optimization. Our future goal is to collect more bugs of each type and conduct further experiments.

One possible explanation for the ranking differences lies in witness selection. OptWit favors candidates with compiler coverage similar to the failing seed while retaining different LLM-assigned mutation categories. Similar coverage helps keep the comparisons relevant to the original failure, but does not necessarily distinguish faulty compiler statements from unaffected ones. Moreover, a mutation category describes the intended source-level change, not whether that change results in informative compiler coverage. These explanations remain hypotheses. We have not isolated the effects of coverage similarity, category diversity, or optimization-specific guidance through ablation experiments.

The runtime results suggest that LLM-based witness generation can substantially reduce the time required to obtain witnesses for compiler fault localization. However, the comparison reflects two different workflows with distinct generation strategies and stopping criteria. Thus, the observed runtime advantage demonstrates lower overall witness-generation time under the evaluated procedures, rather than greater efficiency in generating individual witnesses or an equal number of witnesses.

\subsection{Threats to Validity}
\paragraph{Internal validity.}
The suspected optimization is identified manually from each bug report and, where necessary, from the failing program and reported behavior. We do not consult the confirmed faulty optimization or source file to select it, but the inference remains subjective and may be influenced by information available in historical reports. Mutation policies are also written manually, and their constraints are supplied to the LLM rather than enforced by program analysis. Furthermore, LLM-assigned mutation categories may not always describe the generated changes accurately, affecting witness selection. Validation compares program execution results under passing and failing compiler options, but cannot guarantee the absence of undefined behavior. We reran the publicly available RecBi implementation and repeated the experiments five times to reduce implementation and stochastic variation. Nevertheless, the approaches use different generation strategies and stopping rules, so their measured runtimes characterize the implemented procedures rather than a controlled comparison of cost per witness.

\paragraph{External validity.}
Our evaluation covers 59 reproducible LLVM bugs that span 14 suspected optimization types, drawn from a benchmark used in previous studies; one selected bug was excluded because its failure could not be reproduced. The benchmark does not represent all LLVM versions, failure modes, or optimization types, and several categories contain a few examples. We evaluated an LLM and manually constructed policies, so the findings may differ from other models, compilers, or mutation guidance. The paired runtime analysis further considers only 54 bugs for which both approaches generated passing witnesses. Its runtime advantage should not be generalized to cases where either approach failed.

\subsection{Future Directions}
As a next step, we plan to investigate automatic identification of the suspected optimization and generation of corresponding mutation policies. Lim and Debray's~\cite{lim2021jit} optimization-phase localization approach provides a possible starting point. We envision a two-stage approach in which candidate faulty optimization passes are first identified and then provided to OptWit to guide witness generation and perform fault localization. However, their approach relies on detailed execution tracing and intermediate representation analysis. We therefore plan to investigate whether similar information can be obtained for LLVM at a lower cost, while preserving OptWit's emphasis on lightweight analysis.

Additionally, we plan to investigate how individual components of OptWit contribute to localization effectiveness. Specifically, we will compare optimization-specific mutation policies against generic mutation instructions to assess the benefits of optimization guidance. We will also examine the contribution of witness selection by comparing the current strategy, which combines compiler coverage similarity and mutation-category diversity, with simpler selection methods. Furthermore, we intend to evaluate OptWit on a broader set of compiler bugs and with different LLMs to assess the generalizability of our findings. Finally, because the suspected optimization is currently inferred manually, we will investigate how incorrect optimization hypotheses affect witness generation and localization accuracy, and whether the approach remains effective when the identified optimization differs from the actual faulty pass.
\section{Related Work}\label{sec:related-work}
DiWi~\cite{chen2019compiler} approaches compiler bug isolation by generating passing witness programs from a bug-triggering test program. It employs local mutation operators and heuristic search to generate diverse witnesses, then uses compiler execution coverage to rank suspicious source files through spectrum-based fault localization. RecBi~\cite{chen2020enhanced} extends DiWi by introducing structural mutation operators, such as inserting branches, loops, and function calls. It further employs reinforcement learning to guide mutation selection based on the effectiveness of generated witnesses.

More recently, LLM4CBI~\cite{tu2024isolating} explores using large language models (LLMs) to generate witness programs for compiler bug isolation. It employs program-complexity-guided prompt construction, using data-flow and control-flow analysis to identify mutation targets and locations. LLM4CBI also incorporates reinforcement-learning-based prompt selection and validation feedback to improve witness generation.

Lim and Debray~\cite{lim2021jit} proposed an approach for localizing JIT compiler bugs at the optimization phase. Their technique compares intermediate representations from buggy and non-buggy executions to identify and rank potentially faulty optimization phases. While their work focuses on identifying faulty phases in V8's TurboFan JIT compiler, OptWit uses a suspected LLVM optimization to guide witness generation for file-level fault localization.

These approaches differ in their witness-generation strategies. DiWi and RecBi rely on predefined mutation operators and search, while LLM4CBI combines LLM-based generation with program analysis and adaptive prompt selection. Although these methods address compiler bugs, including optimization-related faults, they do not explicitly use the suspected optimization type to guide witness generation. In contrast, OptWit investigates whether LLMs can generate effective witnesses using limited optimization-specific guidance without relying on expensive program analysis.
\section{Conclusion}\label{sec:conclusion}
Localizing optimization faults in modern compilers is challenging because existing witness-generation techniques often rely on extensive program analyses. 
This paper studies whether an LLM can produce effective witness programs with limited optimization-type information that can result in competitive compiler fault localizations.

Our empirical evaluation on 59 LLVM bugs spanning 14 optimization types demonstrates the feasibility of using LLMs to generate effective witness programs for compiler fault localization. Using limited optimization-specific guidance, the LLM-based approach achieved effectiveness comparable to RecBi, localizing 31 versus 29 bugs within Top-10 and achieving slightly better Top-1 and Top-3 results (RQ1). On the 54 bugs where both approaches successfully generated passing witnesses, it achieved approximately 4.5$\times$ lower median witness-generation runtime (RQ3). The results also show that localization effectiveness varies across optimization types, although the limited number of bugs in some categories prevents broader conclusions (RQ2).

\section*{Acknowledgment}

This work was supported in part by the Faculty Study and Research (FS\&R) and Davidson Research Initiative (DRI) grants at Davidson College.

ChatGPT was used to help edit the language, grammar, and clarity of the manuscript. The authors reviewed the text and take full responsibility for the content.



\bibliographystyle{IEEEtran}
\balance
\bibliography{references}

@inproceedings{chen2019compiler,
	title        = {Compiler bug isolation via effective witness test program generation},
	author       = {Chen, Junjie and Han, Jiaqi and Sun, Peiyi and Zhang, Lingming and Hao, Dan and Zhang, Lu},
	year         = 2019,
	booktitle    = {Proceedings of the 2019 27th ACM Joint Meeting on European Software Engineering Conference and Symposium on the Foundations of Software Engineering},
	pages        = {223--234}
}

@inproceedings{chen2020enhanced,
	title        = {Enhanced compiler bug isolation via memoized search},
	author       = {Chen, Junjie and Ma, Haoyang and Zhang, Lingming},
	year         = 2020,
	booktitle    = {Proceedings of the 35th IEEE/ACM international conference on automated software engineering},
	pages        = {78--89}
}

@article{tu2024isolating,
	title        = {Isolating compiler bugs by generating effective witness programs with large language models},
	author       = {Tu, Haoxin and Zhou, Zhide and Jiang, He and Yusuf, Imam Nur Bani and Li, Yuxian and Jiang, Lingxiao},
	year         = 2024,
	journal      = {IEEE Transactions on Software Engineering},
	publisher    = {IEEE},
	volume       = 50,
	number       = 7,
	pages        = {1768--1788}
}

@inproceedings{yang2022isolating,
	title        = {Isolating Compiler Optimization Faults via Differentiating Finer-grained Options},
	author       = {Yang, Jing and Yang, Yibiao and Sun, Maolin and Wen, Ming and Zhou, Yuming and Jin, Hai},
	year         = 2022,
	booktitle    = {2022 IEEE International Conference on Software Analysis, Evolution and Reengineering (SANER)},
	volume       = {},
	number       = {},
	pages        = {481--491},
	doi          = {10.1109/SANER53432.2022.00065}
}

@article{zhou2022locseq,
	title        = {LocSeq: Automated Localization for Compiler Optimization Sequence Bugs of LLVM},
	author       = {Zhou, Zhide and Jiang, He and Ren, Zhilei and Chen, Yuting and Qiao, Lei},
	year         = 2022,
	journal      = {IEEE Transactions on Reliability},
	volume       = 71,
	number       = 2,
	pages        = {896--910},
	doi          = {10.1109/TR.2022.3165378}
}

@article{yang2025isolating,
	title        = {Isolating Compiler Faults Through Differentiated Compilation Configurations},
	author       = {Yang, Yibiao and Li, Qingyang and Sun, Maolin and Yang, Jing and Wu, Jiangchang and Zhou, Yuming},
	year         = 2025,
	journal      = {IEEE Transactions on Software Engineering},
	volume       = 51,
	number       = 6,
	pages        = {1838--1853},
	doi          = {10.1109/TSE.2025.3569530}
}

@inproceedings{kochhar2016practitioners,
	title        = {Practitioners' expectations on automated fault localization},
	author       = {Kochhar, Pavneet Singh and Xia, Xin and Lo, David and Li, Shanping},
	year         = 2016,
	booktitle    = {Proceedings of the 25th International Symposium on Software Testing and Analysis},
	pages        = {165--176}
}

@misc{openai2025gpt52,
  author       = {{OpenAI}},
  title        = {{GPT-5.2 Model}},
  howpublished = {\url{https://developers.openai.com/api/docs/models/gpt-5.2}},
  year         = {2025}
}

@INPROCEEDINGS{abreu2007testing,
  author={Abreu, Rui and Zoeteweij, Peter and van Gemund, Arjan J.C.},
  booktitle={Testing for DR: Academic and Industrial Conference Practice and Research Techniques - MUTATION (TAICPART-MUTATION 2007)}, 
  title={On the Accuracy of Spectrum-based Fault Localization}, 
  year={2007},
  volume={},
  number={},
  pages={89-98},
  doi={10.1109/TAIC.PART.2007.13}
}

@misc{llvm_vectorizers,
  author       = {{LLVM Project}},
  title        = {{Auto-Vectorization in LLVM}},
  howpublished = {\url{https://llvm.org/docs/Vectorizers.html}},
  note         = {Accessed: 2026-11-13},
  year         = {2026}
}

@misc{llvm_earlycse,
  author       = {{LLVM Project}},
  title        = {{EarlyCSEPass Class Reference}},
  howpublished = {\url{https://llvm.org/doxygen/structllvm_1_1EarlyCSEPass.html}},
  note         = {Accessed: 2026-11-13},
  year         = {2026}
}

@misc{llvm_passes,
  author       = {{LLVM Project}},
  title        = {{LLVM's Analysis and Transform Passes}},
  howpublished = {\url{https://llvm.org/docs/Passes.html}},
  note         = {Accessed: 2026-11-13},
  year         = {2026}
}

@misc{llvm_bug_15920,
  author       = {{LLVM Project}},
  title        = {{LLVM Bug 15920}},
  howpublished = {\url{https://bugs.llvm.org/show_bug.cgi?id=15920}},
  note         = {Accessed: 2026-11-13}
}

@misc{openai_python,
  author       = {{OpenAI}},
  title        = {{OpenAI Python SDK}},
  howpublished = {\url{https://github.com/openai/openai-python}},
  note         = {Accessed: 2026-11-13}
}

@misc{llvm_clang,
  author       = {{LLVM Project}},
  title        = {{Clang: A C Language Family Frontend for LLVM}},
  howpublished = {\url{https://clang.llvm.org/}},
  note         = {Accessed: 2026-11-13}
}

@misc{gcc_gcov,
  author       = {{Free Software Foundation}},
  title        = {{gcov: A Test Coverage Program}},
  howpublished = {\url{https://gcc.gnu.org/onlinedocs/gcc/Gcov.html}},
  note         = {Accessed: 2026-11-13}
}

@inproceedings{lim2021jit,
	title        = {Automated bug localization in JIT compilers},
	author       = {Lim, HeuiChan and Debray, Saumya},
	year         = 2021,
	booktitle    = {Proceedings of the 17th ACM SIGPLAN/SIGOPS International Conference on Virtual Execution Environments},
	location     = {Virtual, USA},
	publisher    = {Association for Computing Machinery},
	address      = {New York, NY, USA},
	series       = {VEE 2021},
	pages        = {153–164},
	doi          = {10.1145/3453933.3454021},
	isbn         = 9781450383943,
	url          = {https://doi.org/10.1145/3453933.3454021},
	numpages     = 12
}

\end{document}